\documentclass[11pt]{article}

\usepackage[a4paper,margin=1in]{geometry}
\usepackage{amsmath,amssymb,amsfonts}
\usepackage{bm}
\usepackage{graphicx}
\usepackage{caption}
\usepackage{subcaption}
\usepackage{physics}
\usepackage{float}
\usepackage{hyperref}
\hypersetup{hidelinks}
\usepackage{cite}
\usepackage{algorithm}
\usepackage{amsthm}
\usepackage{algpseudocode}

\theoremstyle{remark}

\usepackage{enumitem}
\usepackage{refcount}
\usepackage{threeparttable}
\usepackage{array}

\title{Phase-Calibrated Ancilla Interference for Quantum State Projection}
\author{%
Sachin Vaidya\thanks{Principal and corresponding author:
\href{mailto:sachin.v@qpiai.tech}{\nolinkurl{sachin.v@qpiai.tech}}},
Lakshya Priyadarshi\thanks{Lakshya Priyadarshi, Aswanth Krishnan, and Nagendra Nagaraja contributed equally.},
 Aswanth Krishnan\footnotemark[2],
and Nagendra Nagaraja\footnotemark[2]\\[0.4em]
QpiAI India Pvt. Ltd., Bengaluru, Karnataka, India%
}

\date{}

\begin{document}

\maketitle

\begin{abstract}
In tasks such as excited-state estimation and subspace construction, an input quantum state may contain an unwanted component along a known reference state. We propose an ancilla-assisted interference construction that removes this component while preserving coherence among the remaining components. Fixed preparation circuits place the input and reference states in coherent branches. Once their relative weight and phase are calibrated, destructive interference cancels the reference-state component, and ancilla postselection yields the desired orthogonal state.

We analyze two ways to calibrate the phase. Both begin with an overlap-magnitude estimate obtained through inverse reference-state preparation and data-register measurement. The first measures the residual reference-state overlap after ancilla postselection, requiring further inverse preparation and data-register measurements. The second infers that residual from the projection-ancilla outcome probability alone during calibration. Each uses its measurement results to infer the magnitude of the relative phase and, when needed, tests candidate phases to find the setting that cancels the unwanted component. We then compare the interference construction with the established compute-mark-uncompute protocol, deriving ideal postselection probabilities and examining circuit-resource and statistical trade-offs.
\end{abstract}

\vspace*{10pt}


\section{Introduction}

Quantum state preparation, transformation, and measurement constitute the fundamental building blocks of quantum computation. Many quantum algorithms operate by preparing a desired quantum state, manipulating it through a sequence of unitary operations, and subsequently extracting information through measurement. In numerous applications, however, one is interested not in the complete quantum state itself, but rather in selectively removing a known component while preserving the remainder of the quantum superposition. Such a projection operation naturally arises in quantum simulation, variational quantum algorithms, quantum chemistry, quantum machine learning, amplitude amplification, state preparation, and quantum error correction, where eliminating undesired state components can simplify subsequent computation or enforce desired constraints.

Mathematically, the desired operation corresponds to projecting an arbitrary quantum state onto the subspace orthogonal to a selected reference state. Given an input state containing a known basis component, the objective is to coherently remove that component while leaving all orthogonal components unchanged up to normalization. Although this operation is conceptually straightforward when expressed as a projection operator, its direct realization on a gate-model quantum computer is considerably less obvious. Projection operators are inherently non-unitary, whereas quantum circuits are composed primarily of unitary transformations supplemented by measurements and classical feed-forward. Consequently, implementing such projections generally requires indirect constructions.

Several techniques related to this objective have been investigated in the quantum computing literature. A projective measurement that distinguishes the reference state from its orthogonal complement, followed by postselection on the latter outcome, removes the reference component while preserving coherence within the selected subspace \cite{nielsen2000, preskill2018measurement}. Selective reflections and amplitude amplification provide related ways to manipulate state amplitudes coherently \cite{brassard2002,zhang2021}. Quantum state tomography and related state-characterization techniques can determine the complete quantum state, after which the desired projection may be computed classically; however, complete state reconstruction is typically expensive in both quantum measurements and classical post-processing and often provides substantially more information than is required for the projection task itself. Here we use an explicit circuit realization of the projective filter as a baseline for an ancilla-assisted interference construction.

This work considers the following problem. Suppose a quantum state contains a known reference-state component together with an unknown orthogonal component. Can one construct a quantum circuit that removes only the selected reference-state component while preserving the remaining superposition, without requiring complete reconstruction of the quantum state? Furthermore, can such a procedure be realized using different quantum resource trade-offs so that implementations may be adapted to the capabilities of different quantum hardware platforms?

To address these questions, we analyze an ancilla-assisted interference construction and compare it with a compute-mark-uncompute implementation of the established projective filter. In the comparison construction, the reference state is mapped to a computational-basis state through the inverse of its preparation unitary, coherently identified using a multi-controlled marking operation, and subsequently restored using the corresponding forward unitary. Ancilla postselection then removes the selected state component exactly without requiring estimation of its overlap coefficient or assumptions regarding its relative phase. Its main circuit costs arise from inverse reference-state preparation and multi-controlled marking. The interference construction approaches the same objective by exploiting coherent interference. A coherently prepared reference-state branch interferes with the input-state branch through a projection ancilla. The overlap magnitude is first estimated using $U^\dagger$ and computational-basis measurements. The phase can then be calibrated either through a conditional residual-overlap measurement, which additionally applies $U^\dagger$ during each calibration experiment, or by directly measuring the projection ancilla. The latter avoids data-register readout and inverse reference-state synthesis during the phase-calibration stage. The final coherent projection circuit still uses only ancilla postselection. This method avoids the multi-controlled marking operation but incurs controlled state-preparation and calibration costs.

The two constructions represent different combinations of ancillary-qubit usage, circuit depth, quantum measurements, and classical post-processing. We use the compute-mark-uncompute implementation as a baseline for assessing the interference construction. Their relative cost depends on the preparation circuits, controlled-gate decompositions, and hardware architecture.

The analysis and contributions of this work are summarized as follows.

\begin{enumerate}
\item We formulate the problem of coherently projecting an arbitrary quantum state onto the orthogonal complement of a selected reference state using gate-model quantum circuits.

\item For comparison, we analyze an explicit compute-mark-uncompute realization of the established complementary projective measurement, including its postselection probability and resource requirements.

\item We develop a rotation-based interference projection protocol together with two distinct phase-calibration strategies: conditional residual-overlap estimation and direct ancilla-only probability estimation. The latter eliminates $U^\dagger$ and data-register measurements from the calibration loop, although both strategies share an initial overlap-magnitude measurement.

\item We derive the mathematical formulation of both protocols, establish their correctness, and analyze their quantum resource requirements.

\item We compare the two protocols and discuss the trade-offs between ancillary-qubit resources, circuit depth, measurement complexity, and classical processing, thereby providing guidance regarding their suitability for different quantum computing architectures. 

\end{enumerate}

The remainder of this paper is organized as follows. Section~\ref{sec:prob_formulation} introduces the mathematical formulation of the projection problem, and Section~\ref{sec:related_work} reviews related work. Sections~\ref{sec:compute-mark-uncompute} and~\ref{sec:rotation_based_interference} present the compute-mark-uncompute and rotation-based interference protocols, respectively, together with their mathematical analyses and correctness proofs. Section~\ref{sec:generalizations} discusses generalizations to multiple states and higher-dimensional subspaces, while Section~\ref{sec:comparison} compares the resource requirements and trade-offs of the two protocols. Section~\ref{sec:noise_and_error} analyzes noise and estimation errors, Section~\ref{sec:applications} discusses potential applications, Section~\ref{sec:discussion} provides a broader discussion, and Section~\ref{sec:conclusion} concludes the paper.

\section{Problem Formulation}\label{sec:prob_formulation}

This work considers the problem of coherently projecting an arbitrary quantum state onto the subspace orthogonal to a specified reference state using gate-model quantum circuits. Unlike classical linear algebra, where projection operators may be applied directly, quantum computation is fundamentally restricted to unitary evolution supplemented by measurement and classical feed-forward. Since orthogonal projection is intrinsically a non-unitary operation, its realization on a quantum computer necessarily requires an indirect implementation. The objective of this work is therefore to analyze quantum circuits that reproduce the action of the desired projection while employing only physically realizable quantum operations.

Throughout this paper, we assume that the reference state to be removed is known and can be prepared efficiently using a state-preparation circuit. No assumptions are made regarding the remaining components of the input state, which may be arbitrary. The two constructions are applicable to general pure quantum states and differ primarily in the quantum resources required to realize the projection operation.

\subsection{Notation and Preliminaries}
Consider an $n$-qubit Hilbert space $\mathcal{H}\cong\mathbb{C}^{2^n}$. Let $\ket{\phi} \in \mathcal{H}$ denote a normalized reference state satisfying $\braket{\phi}{\phi}=1$.

We assume that known state-preparation unitaries $U$ and $V$ exist such that
\begin{equation}
U\ket{0^n}=\ket{\phi}, \qquad V\ket{0^n}=\ket{\psi}.
\end{equation}

The availability of such a unitary is a natural assumption in many quantum algorithms where the state to be removed is itself generated by a known quantum circuit.

Let the input state be $\ket{\psi}\in\mathcal{H}$, which may be expressed as

\begin{equation}
\ket{\psi}=\alpha\ket{\phi} + \ket{\psi_\perp},
\end{equation}
where, for consistency, we write the overlap coefficient between the input and reference states as

\begin{equation}
\alpha=\braket{\phi}{\psi} = |\alpha|e^{i\varphi},
\end{equation}
where $|\alpha|$ is its magnitude and $\varphi$ is its phase relative to the phase convention chosen for the prepared reference state. When the phase is not relevant, only $|\alpha|$ will be used. Note that $\braket{\phi}{\psi_\perp}=0$.

The orthogonal component may therefore be written as

\begin{equation}
\ket{\psi_\perp}=(I-\ket{\phi}\bra{\phi})\ket{\psi}.
\end{equation}
Throughout this paper, global phases are considered physically irrelevant. Relative phases between different components of the quantum state, however, play an essential role in coherent interference and are therefore retained whenever required. Because the states $\ket{\phi}$ and $\ket{\psi}$ are normalized, $\braket{\psi_\perp}{\psi_\perp} = 1 - |\alpha|^2$.

The constructions studied here employ standard gate-model quantum computation consisting of unitary transformations, ancillary qubits, computational-basis measurements, controlled operations, and classical postselection. Unless otherwise stated, all ancillary qubits are initialized in the computational basis state $\ket{0}$.

\subsection{Projection onto an Orthogonal Subspace}

The orthogonal projector associated with the reference state $\ket{\phi}$ is given by

\begin{equation}
P_\phi=\ket{\phi}\bra{\phi},
\end{equation}
while the complementary projector onto the orthogonal subspace is

\begin{equation}
P_\perp=I-\ket{\phi}\bra{\phi}.
\end{equation}

Applying this projector to the input state yields

\begin{equation}
P_\perp\ket{\psi}=(I-\ket{\phi}\bra{\phi})\ket{\psi}=\ket{\psi}-\alpha\ket{\phi}.
\end{equation}

Since

\begin{equation}
\ket{\psi}=\alpha\ket{\phi}+\ket{\psi_\perp},
\end{equation}
it immediately follows that

\begin{equation}
P_\perp\ket{\psi}=\ket{\psi_\perp},
\end{equation}
which is orthogonal to the reference state by construction.

In general,

\begin{equation}
\|P_\perp\ket{\psi}\|^2=1-|\alpha|^2,
\end{equation}
and therefore the normalized projected state is

\begin{equation}
\ket{\widetilde{\psi}_\perp}=\frac{\ket{\psi_\perp}}{\sqrt{1-|\alpha|^2}},
\end{equation}
provided that $|\alpha|\neq1$. The special case $|\alpha|=1$ corresponds to $\ket{\psi}$ and $\ket{\phi}$ being identical up to a global phase, in which case the orthogonal projection is identically zero.

Although the mathematical projector has an elementary analytical form, its direct implementation on a quantum computer is not straightforward because $P_\perp$ is non-unitary. Consequently, one must instead construct quantum circuits whose combined action, together with measurement and postselection, reproduces the effect of the desired projection. Postselection following these unitary operations yields the normalized projected state.

\begin{figure}[t]
\centering
\includegraphics[width=\textwidth]{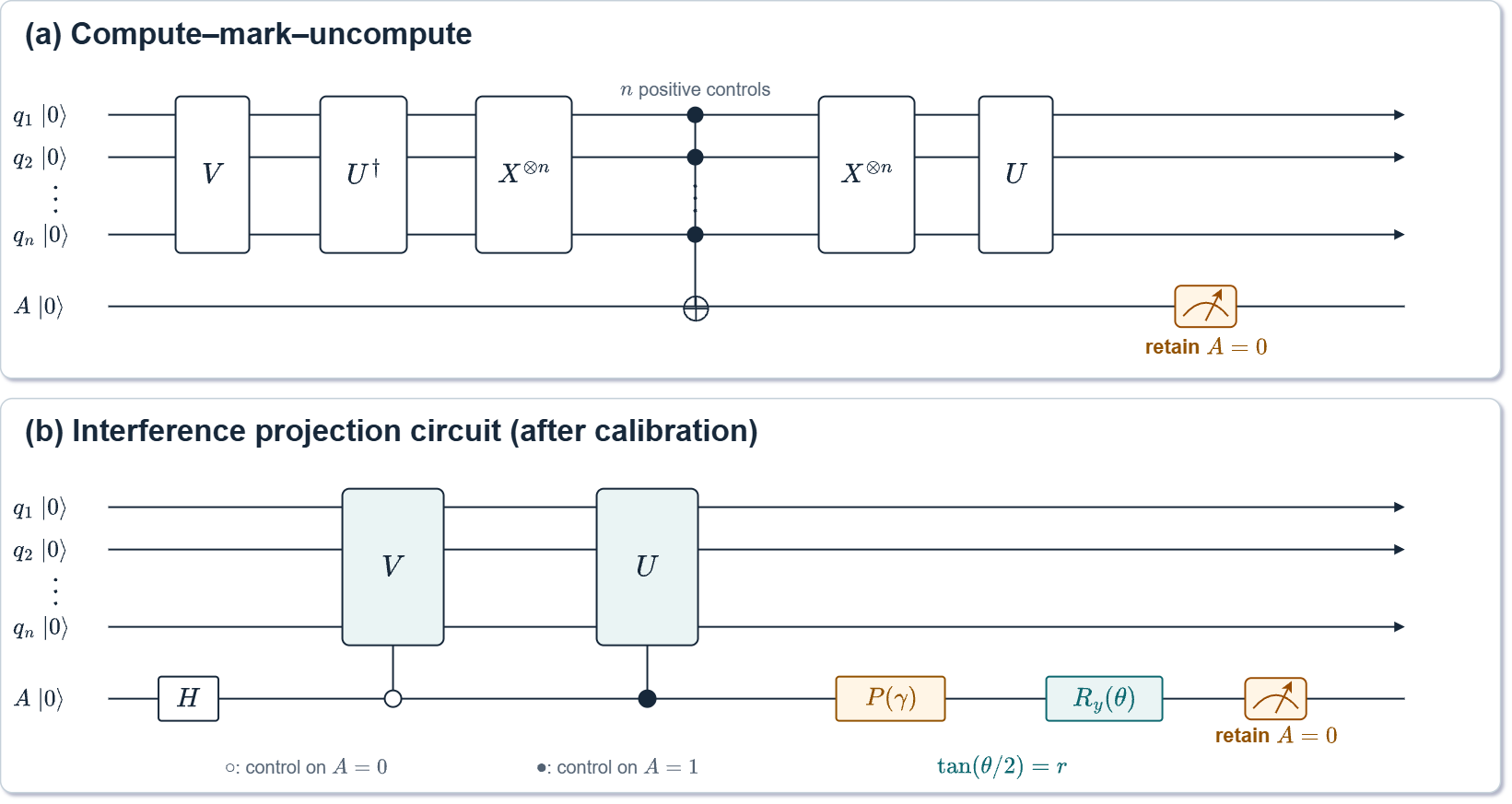}
\caption{Logical circuits for the two projection constructions. (a) Compute-mark-uncompute uses positive controls on all $n$ data qubits to mark the reference component on the ancilla. (b) An empty control applies $V$ when $A=0$, and a full control applies $U$ when $A=1$. The ancilla phase gate $P(\gamma)=\ket{0}\bra{0}+e^{i\gamma}\ket{1}\bra{1}$ sets the relative branch phase. The controlled preparations act sequentially on the same data register. In both circuits, only the ancilla is measured in the final projection run, and outcome $A=0$ is retained.}
\label{fig:protocol_overview}
\end{figure}

Figure~\ref{fig:protocol_overview} compares the logical circuits for the two constructions. Here $V\ket{0^n}=\ket{\psi}$ prepares the input state, $U\ket{0^n}=\ket{\phi}$ prepares the reference state, and $A$ denotes the ancilla. The operations in each circuit are explained in the corresponding sections.

\subsection{Problem Statement}

The problem considered in this work may now be stated precisely.

Given

\begin{enumerate}
\item an arbitrary normalized quantum state
\begin{equation}
\ket{\psi}=\alpha\ket{\phi}+\ket{\psi_\perp},
\end{equation}

\item a known reference state
\begin{equation}
\ket{\phi}=U\ket{0^n},
\end{equation}

\item and the corresponding state-preparation unitary
\begin{equation}
U,
\end{equation}

\end{enumerate}

construct a quantum protocol that outputs the normalized state

\begin{equation}
\ket{\widetilde{\psi}_\perp}=\frac{(I-\ket{\phi}\bra{\phi})\ket{\psi}}{\sqrt{1-|\braket{\phi}{\psi}|^2}}
\end{equation}
using only operations available within the gate model of quantum computation.

The protocol should preserve coherence among all components orthogonal to the reference state while removing the selected component through coherent quantum operations. Furthermore, the protocol should be realizable using practical quantum circuits composed of unitary gates, ancillary qubits, measurements, and classical post-processing, and should admit alternative implementations that trade ancillary-qubit requirements against circuit depth, measurement overhead, and classical computation depending on the available quantum hardware resources.

The remainder of this paper presents two complementary approaches to this problem. The first employs a compute-mark-uncompute construction that coherently identifies and removes the desired component without overlap estimation. The second achieves the same objective through coherent interference between the input state and an independently prepared reference state, thereby avoiding an explicit multi-controlled marking operation at the expense of additional characterization and calibration measurements.

\section{Background and Related Techniques}
\label{sec:related_work}

Projection operators are fundamental to quantum mechanics and quantum
information processing. For a normalized reference state $\ket{\phi}$,
the projector onto its orthogonal complement is

\begin{equation}
P_\perp = I-\ket{\phi}\bra{\phi}.
\end{equation}

Although this operator is non-unitary, its action can be realized
probabilistically through suitable quantum measurements and
postselection. When the reference state is prepared by a known
unitary $U$, such that $U\ket{0^n}=\ket{\phi}$, the corresponding
projection can be implemented using inverse state preparation,
conditional marking, and uncomputation. These operations are
closely related to established quantum circuit constructions
involving reversible computation, controlled operations, and
projective measurements \cite{nielsen2000}.

Related quantum-state filtering problems have been studied in unambiguous state discrimination \cite{bergou2005}. Quantum Gram-Schmidt procedures have used controlled reflections and ancilla postselection to extract orthogonal components of row states in a QRAM-based setting \cite{zhang2021}. The compute-mark-uncompute circuit studied here was derived independently, but its projective-filtering operation is established in prior work. We use it as a baseline for analyzing the calibrated interference construction and their respective state-preparation requirements.

Related techniques appear in amplitude amplification, quantum state preparation, and quantum linear algebra. Amplitude amplification and Grover-type algorithms employ selective reflections to manipulate state amplitudes coherently \cite{brassard2002,nielsen2000}, while linear-combination-of-unitaries and block-encoding methods provide general frameworks for implementing non-unitary transformations through ancillary systems and postselection \cite{childs2012,gilyen2019}. Although these techniques differ in their immediate objectives, they share several of the underlying quantum circuit primitives employed in state projection.

Quantum state overlap estimation and characterization provide
additional relevant tools. The SWAP test, Hadamard test, and related
interference methods allow overlaps and expectation values to be
estimated using ancillary measurements
\cite{buhrman2001,nielsen2000}. More general state-characterization
methods, including conventional quantum state tomography,
compressed-sensing tomography, and classical shadows, provide
different approaches to recovering information about quantum
states \cite{paris2004,james2001,gross2010,haah2017,huang2020}.
For the projection problem considered here, however, only the
overlap magnitude and relative phase associated with a specified
reference state are needed when employing interference-based
projection.

Building upon these established techniques, the present work
analyzes an ancilla-assisted interference construction and compares
it with the compute-mark-uncompute realization of the same projection.
Particular attention is given to their mathematical correctness,
resource requirements, and implementation trade-offs. For the
interference-based protocol, we additionally investigate
alternative phase-calibration procedures, including a method
that relies exclusively on projection-ancilla measurements
during calibration, without requiring inverse reference-state
preparation or data-register readout.

\section{Compute-Mark-Uncompute Projection}\label{sec:compute-mark-uncompute}

\subsection{Underlying Principle}

The comparison construction uses compute-mark-uncompute, a common paradigm for identifying computational states while preserving coherence \cite{nielsen2000, preskill2015circuits}. The central idea is to temporarily transform the quantum state into a representation in which the desired component occupies a known computational basis state. A coherent marking operation then selectively identifies this component using an ancillary qubit, after which the inverse transformation restores the original state representation. By combining the marking operation with ancilla postselection, the target-state component may be removed while preserving the remaining superposition.

Suppose that the objective is to remove a known reference state

\begin{equation}
\ket{\phi}=U\ket{0^n},
\end{equation}
from an arbitrary input state

\begin{equation}
\ket{\psi}=\alpha\ket{\phi}+\ket{\psi_\perp},
\end{equation}
where

\begin{equation}
\braket{\phi}{\psi_\perp}=0.
\end{equation}

Rather than attempting to distinguish the reference state directly within the original Hilbert space, the compute-mark-uncompute construction first applies the inverse preparation unitary $U^\dagger$.

Since

\begin{equation}
U^\dagger\ket{\phi}=\ket{0^n},
\end{equation}
the reference-state component is mapped onto the computational basis state $\ket{0^n}$, while every state orthogonal to $\ket{\phi}$ is mapped to a corresponding orthogonal state. Consequently, the transformed quantum state may be written as

\begin{equation}
U^\dagger\ket{\psi}=\alpha\ket{0^n}+\sum_{x>0}\beta_x\ket{\chi_x},
\end{equation}
where the states $U^\dagger \ket{\psi_\perp} \sim \{\ket{\chi_x}\}$ denote computational-basis superpositions orthogonal to $\ket{0^n}$.

The computational basis provides a natural setting for coherent state identification because multi-controlled quantum gates may be conditioned directly upon basis states. To simplify the implementation of the controlled operation, the protocol subsequently applies Pauli-$X$ gates to every system qubit. This transforms the distinguished computational basis state according to

\begin{equation}
\ket{0^n} \longrightarrow \ket{1^n},
\end{equation}
allowing a conventional multi-controlled NOT gate to recognize the desired component through positive controls on all qubits. Importantly, this transformation affects every basis state identically and therefore preserves all relative amplitudes and phases within the quantum state.

A multi-controlled NOT gate is then applied using the transformed system register as the control and a single ancillary qubit initialized in the state $\ket{0}_A$ as the target. Because only the computational basis state $\ket{1^n}$ satisfies every control condition simultaneously, the ancillary qubit is flipped exclusively when the system occupies the transformed reference-state component. No information regarding the amplitudes of the remaining basis states is required, and all orthogonal components evolve coherently without modification.

Finally, the initial transformations are reversed by applying the same sequence of Pauli-$X$ gates followed by the forward state-preparation unitary $U$. This uncomputation step restores every component of the quantum state to its original representation while preserving information in the ancillary qubit about whether the system originated from the selected reference state. The resulting joint system-ancilla state therefore becomes an entangled superposition in which the reference-state component is uniquely correlated with one ancilla basis state, while every orthogonal component remains correlated with the complementary ancilla basis state.

The desired projection is completed through measurement of the ancillary qubit. Postselecting the ancilla in the branch corresponding to the orthogonal components removes the reference-state contribution entirely, leaving only the projection of the original quantum state onto the subspace orthogonal to $\ket{\phi}$. Since the protocol neither estimates nor modifies the overlap coefficient explicitly, no assumptions regarding the magnitude or relative phase of the reference-state amplitude are required. Furthermore, because the identification of the target component is performed coherently through reversible quantum operations, the protocol is naturally compatible with fault-tolerant quantum computation and admits a variety of multi-controlled gate decompositions depending upon the available quantum hardware resources.

The protocol therefore consists of three logical stages: computation of a basis representation in which the reference state is uniquely identifiable, coherent marking of that component, and uncomputation of the temporary basis representation. The following subsection gives the explicit circuit construction, while the subsequent mathematical analysis and correctness proof formalize the resulting state transformation.

\subsection{Quantum Circuit Construction}

The compute-mark-uncompute protocol consists of a sequence of reversible quantum operations followed by ancilla postselection. The circuit requires an $n$-qubit system register containing the input state together with a single projection ancilla. Depending upon the implementation of the multi-controlled operation, additional work ancillas may also be required. Throughout this section, the projection ancilla is assumed to be initialized in the computational basis state $\ket{0}_A$.

The protocol begins with the preparation of the input state

\begin{equation}
\ket{\psi}
=
\alpha\ket{\phi}
+
\ket{\psi_\perp},
\end{equation}
where

\begin{equation}
\ket{\phi}
=
U\ket{0^n}
\end{equation}
denotes the reference state to be removed and
\begin{equation}
\ket{\psi} = V \ket{0^n}
\end{equation}
denotes the full initial state to be prepared. The unitaries $U$ and $V$ are assumed to be known, allowing both the preparation unitary $U$ and its inverse $U^\dagger$ to be implemented on the quantum processor.

The first stage of the protocol applies the inverse state-preparation unitary $U^\dagger$ to the system register. This operation maps the reference state onto the computational basis state $\ket{0^n}$, while preserving orthogonality of all remaining components. Consequently, the desired state component is transformed into a computational basis state that may be identified using standard controlled quantum gates.

The second stage applies Pauli-$X$ gates to every system qubit, $X^{\otimes n}$, thereby converting

\begin{equation}
\ket{0^n}
\longrightarrow
\ket{1^n}.
\end{equation}

This transformation enables the use of a conventional positively controlled multi-controlled NOT gate. Since the same bit-flip operation is applied to every computational basis state, no information regarding the amplitudes or relative phases of the quantum state is altered.

Next, a multi-controlled NOT gate is applied using the transformed system register as the control and the projection ancilla as the target. The ancilla flips if and only if every system qubit occupies the state $\ket{1}$, which occurs exclusively for the transformed reference-state component. All orthogonal components leave the ancilla unchanged. The marking operation is therefore entirely coherent and does not require measurement or classical processing.

Following the marking stage, the temporary computational-basis transformation is reversed. The Pauli-$X$ gates are first reapplied to restore the original computational basis, after which the forward state-preparation unitary $U$ is executed. This uncomputation step restores the system register to its original representation while preserving the information encoded in the ancillary qubit regarding whether the system originated from the selected reference state.

At this stage, the reference-state component is correlated with one computational basis state of the projection ancilla, whereas every orthogonal component remains correlated with the complementary ancilla state. Measurement of the projection ancilla therefore separates the desired component from the remainder of the quantum state. Postselection of the branch corresponding to the orthogonal subspace produces the projected quantum state, while the complementary branch contains the isolated reference-state component.

The complete sequence of quantum operations may therefore be summarized as

\begin{equation}
U^\dagger
\;\longrightarrow\;
X^{\otimes n}
\;\longrightarrow\;
\mathrm{mCNOT}
\;\longrightarrow\;
X^{\otimes n}
\;\longrightarrow\;
U
\;\longrightarrow\;
\text{Ancilla Measurement}.
\end{equation}

The protocol itself is independent of the particular decomposition employed for the multi-controlled operation. Depending upon the target quantum hardware and available ancillary resources, the multi-controlled gate may be realized using clean-ancilla constructions, dirty-ancilla constructions, relative-phase implementations, divide-and-conquer decompositions, incrementor-based methods, or other equivalent realizations. Since these constructions differ only in their implementation cost rather than the logical action of the protocol, they all realize the same projection algorithm while exhibiting different trade-offs in ancillary-qubit usage, circuit depth, and fault-tolerant resource requirements.

In panel (a) of Figure~\ref{fig:protocol_overview}, $U^\dagger$ maps the reference state to $\ket{0^n}$. The first $X^{\otimes n}$ maps this state to the all-one state, allowing the multiply controlled gate to flip the ancilla for the reference component. The second $X^{\otimes n}$ and $U$ restore the data register.

The next subsection develops the mathematical evolution of the quantum state through each stage of the circuit and formally demonstrates that postselection of the projection ancilla produces the desired orthogonal projection.

\subsection{Mathematical Analysis}

We now derive the complete state evolution of the compute-mark-uncompute projection protocol.

Let the input state be

\begin{equation}
\ket{\psi}=\alpha\ket{\phi}+\ket{\psi_\perp},
\end{equation}
where

\begin{equation}
\ket{\phi}=U\ket{0^n} \quad \text{and} \quad \ket{\psi} = V \ket{0^n},
\end{equation}
and

\begin{equation}
\braket{\phi}{\psi_\perp}=0.
\end{equation}

Since $U$ is unitary, the orthogonal component may be expanded in the basis generated by applying $U$ to the computational basis,

\begin{equation}
\ket{\psi_\perp}=\sum_{x\neq0}\beta_xU\ket{\chi_x},
\end{equation}
where

\begin{equation}
\sum_{x\neq0}|\beta_x|^2=1-|\alpha|^2.
\end{equation}

The initial joint system-ancilla state is therefore

\begin{equation}
\ket{\Psi_0}
=
\left(
\alpha U\ket{0^n}
+
\sum_{x\neq0}\beta_xU\ket{\chi_x}
\right)
\ket{0}_A.
\end{equation}

The first stage applies the inverse preparation unitary, $U^\dagger$, yielding

\begin{equation}
\ket{\Psi_1}
=
\left(
\alpha\ket{0^n}
+
\sum_{x\neq0}\beta_x\ket{\chi_x}
\right)
\ket{0}_A.
\end{equation}

Next, Pauli-$X$ gates are applied to every system qubit, $X^{\otimes n}$, which transform every computational basis state according to

\begin{equation}
\ket{\chi_x}
\longrightarrow
\ket{\bar{\chi_x}},
\end{equation}
where $\bar{\chi_x}$ denotes the bitwise complement of the binary string $\chi_x$. This also transforms

\begin{equation}
\ket{0^n}
\longrightarrow
\ket{1^n}.
\end{equation}

The quantum state therefore becomes

\begin{equation}
\ket{\Psi_2}
=
\left(
\alpha\ket{1^n}
+
\sum_{x\neq0}\beta_x\ket{\bar{\chi_x}}
\right)
\ket{0}_A.
\end{equation}

A multi-controlled NOT gate is now applied using the system register as the control and the ancillary qubit as the target. Since only the computational basis state $\ket{1^n}$ satisfies every control condition simultaneously, only the reference-state component flips the ancilla,

\begin{equation}
\ket{\Psi_3}
=
\alpha\ket{1^n}\ket{1}_A
+
\sum_{x\neq0}\beta_x\ket{\bar{\chi_x}}\ket{0}_A.
\end{equation}

The temporary basis transformation is subsequently reversed by reapplying $X^{\otimes n}$, giving

\begin{equation}
\ket{\Psi_4}
=
\alpha\ket{0^n}\ket{1}_A
+
\sum_{x\neq0}\beta_x\ket{\chi_x}\ket{0}_A.
\end{equation}

Finally, the forward preparation unitary $U$ is applied to the system register,

\begin{equation}
\ket{\Psi_5}
=
\alpha\ket{\phi}\ket{1}_A
+
\sum_{x\neq0}\beta_xU\ket{\chi_x}\ket{0}_A.
\end{equation}

Recognizing that

\begin{equation}
\sum_{x\neq0}\beta_xU\ket{\chi_x}
=
\ket{\psi_\perp},
\end{equation}
the final joint state may be written compactly as

\begin{equation}
\ket{\Psi_5}
=
\alpha\ket{\phi}\ket{1}_A
+
\ket{\psi_\perp}\ket{0}_A.
\end{equation}

Measurement of the ancillary qubit therefore produces two possible outcomes. If the ancilla is measured in the state $\ket{1}_A$, the system collapses to $\ket{\phi}$, with probability

\begin{equation}
|\alpha|^2.
\end{equation}

Conversely, if the ancilla is measured in the state $\ket{0}_A$, the system collapses to $\ket{\psi_\perp}$, with probability

\begin{equation}
1-|\alpha|^2.
\end{equation}

After normalization, the postselected state becomes

\begin{equation}
\frac{\ket{\psi_\perp}}{\sqrt{1-|\alpha|^2}}
=
\frac{(I-\ket{\phi}\bra{\phi})\ket{\psi}}{\sqrt{1-|\alpha|^2}},
\end{equation}
which is precisely the desired projection onto the subspace orthogonal to the reference state.

Several observations follow from this derivation. First, the protocol never requires explicit estimation of the overlap coefficient $\alpha$, since the separation of the reference-state component is achieved coherently through reversible quantum operations. Second, no assumptions are required regarding the magnitude or complex phase of $\alpha$, as the protocol treats the entire reference-state amplitude as a single quantum object throughout the computation. Finally, the derivation is independent of the particular realization of the multi-controlled NOT gate. Consequently, any logically equivalent implementation of the marking operation yields exactly the same projected state, differing only in physical resource requirements such as ancillary-qubit count, circuit depth, and fault-tolerant gate cost.

\subsection{Correctness Proof}

We now establish that the compute-mark-uncompute protocol exactly implements projection onto the subspace orthogonal to the reference state.

\paragraph{Theorem.}

Let

\begin{equation}
\ket{\psi}=\alpha\ket{\phi}+\ket{\psi_\perp},
\end{equation}
where

\begin{equation}
\braket{\phi}{\psi_\perp}=0,
\end{equation}
and let

\begin{equation}
\ket{\phi}=U\ket{0^n}
\end{equation}
be a known reference state. Then, conditioned upon measuring the projection ancilla in the state $\ket{0}_A$, the compute-mark-uncompute protocol outputs

\begin{equation}
\frac{(I-\ket{\phi}\bra{\phi})\ket{\psi}}{\sqrt{1-|\alpha|^2}},
\end{equation}
provided that $|\alpha|<1$.

\paragraph{Proof.}

From the mathematical derivation of the previous subsection, the final joint state immediately before ancilla measurement is

\begin{equation}
\ket{\Psi_5}
=
\alpha\ket{\phi}\ket{1}_A
+
\ket{\psi_\perp}\ket{0}_A.
\end{equation}

Projecting onto the ancilla state $\ket{0}_A$ therefore gives

\begin{equation}
(I\otimes\ket{0}_A\bra{0})
\ket{\Psi_5}
=
\ket{\psi_\perp}\ket{0}_A.
\end{equation}

Conditioning on the ancilla outcome $\ket{0}_A$ leaves the unnormalized data-register state $\ket{\psi_\perp}$.

Since

\begin{equation}
\ket{\psi_\perp}
=
(I-\ket{\phi}\bra{\phi})\ket{\psi},
\end{equation}
the normalized postselected output is

\begin{equation}
\frac{\ket{\psi_\perp}}{\sqrt{\braket{\psi_\perp}{\psi_\perp}}}.
\end{equation}

Furthermore,

\begin{equation}
\braket{\psi_\perp}{\psi_\perp}
=
\bra{\psi}
(I-\ket{\phi}\bra{\phi})
\ket{\psi}
=
1-|\alpha|^2,
\end{equation}
where the last equality follows from the normalization of $\ket{\psi}$ and the definition

\begin{equation}
\alpha=\braket{\phi}{\psi}.
\end{equation}

Consequently,

\begin{equation}
\frac{\ket{\psi_\perp}}{\sqrt{\braket{\psi_\perp}{\psi_\perp}}}
=
\frac{(I-\ket{\phi}\bra{\phi})\ket{\psi}}{\sqrt{1-|\alpha|^2}},
\end{equation}
which is precisely the desired orthogonal projection.

The probability of successful projection equals the probability of observing the ancilla in the state $\ket{0}_A$, namely

\begin{equation}
P_{\mathrm{succ}}
=
\braket{\psi_\perp}{\psi_\perp}
=
1-|\alpha|^2.
\end{equation}

Thus, whenever the protocol succeeds, the output state is exactly the normalized projection of the input state onto the orthogonal complement of $\ket{\phi}$. Conversely, the complementary measurement outcome occurs with probability

\begin{equation}
|\alpha|^2,
\end{equation}
in which case the system collapses to the isolated reference state $\ket{\phi}$. Therefore, the protocol faithfully separates the reference-state component from its orthogonal complement without requiring explicit estimation of the overlap coefficient or assumptions regarding its complex phase.

This completes the proof.
\hfill$\square$

\subsection{Resource Requirements}

The compute-mark-uncompute projection protocol requires resources associated with three distinct operations: reversible state preparation, coherent marking of the reference-state component, and ancilla postselection. The total resource cost therefore depends not only upon the size of the quantum register but also upon the implementation of the underlying state-preparation circuit and the chosen realization of the multi-controlled operation.

For an $n$-qubit input state, the protocol requires an $n$-qubit system register together with one projection ancilla responsible for coherently separating the reference-state component from its orthogonal complement. Depending upon the decomposition employed for the multi-controlled NOT gate, additional work ancillas may also be required. Excluding ancillas internal to state-preparation circuits, the qubit requirement may be expressed as

\begin{equation}
N_{\mathrm{qubits}}
=
n
+
1
+
N_{\mathrm{work}},
\end{equation}
where $N_{\mathrm{work}}$ depends solely upon the selected multi-controlled gate implementation.

The quantum circuit consists of one application of the inverse state-preparation unitary $U^\dagger$, one application of the forward reference state-preparation unitary $U$, two layers of transversal Pauli-$X$ gates, a single multi-controlled NOT operation, and one computational-basis measurement performed on the projection ancilla. Additionally full state $\ket{\psi}$ preparation unitary $V$ also adds to the depth. If $D_V$ denotes the circuit depth of the full state preparation unitary, $D_U$ denotes the circuit depth of the reference state-preparation unitary and $D_{\mathrm{mCNOT}}$ denotes the depth of the selected multi-controlled gate implementation, the overall circuit depth satisfies

\begin{equation}
D_{\mathrm{total}}
=
D_V
+
2D_U
+
2
+
D_{\mathrm{mCNOT}},
\end{equation}
where the contribution of the Pauli-$X$ layers is constant owing to their transversal implementation.

Unlike overlap-estimation approaches to be discussed in subsequent sections, the compute-mark-uncompute protocol does not require iterative amplitude estimation, phase estimation, or adaptive classical optimization during execution. Apart from postselection on the projection ancilla, the protocol is entirely coherent and therefore incurs negligible classical computational overhead. Furthermore, the overlap coefficient

\begin{equation}
\alpha=\braket{\phi}{\psi}
\end{equation}
never needs to be estimated explicitly, eliminating an important source of statistical uncertainty that would otherwise arise from repeated quantum measurements.

The probability of successful projection equals

\begin{equation}
P_{\mathrm{succ}}
=
1-|\alpha|^2,
\end{equation}
which depends solely upon the overlap between the input state and the reference state. Consequently, the expected number of repeated circuit executions required to obtain one successful projection scales as

\begin{equation}
\frac{1}{1-|\alpha|^2}.
\end{equation}

When the overlap is small, the protocol succeeds with high probability, whereas input states dominated by the reference-state component naturally require a larger number of postselected executions.

Different implementations of the multi-controlled operation modify ancillary-qubit usage, circuit depth, and fault-tolerant resource costs while leaving the logical action of the projection protocol unchanged.

\subsection{Alternative Multi-Controlled Gate Implementations}

The compute-mark-uncompute protocol requires a multi-controlled NOT gate that flips the projection ancilla when all system qubits occupy the computational basis state $\ket{1^n}$. The logical operation may be implemented using different established multi-controlled gate decompositions, including clean-ancilla, dirty-ancilla, and ancilla-free constructions \cite{barenco1995}. These implementations offer different trade-offs between ancillary-qubit requirements, circuit depth, and gate complexity.

Relative-phase multi-controlled gate constructions provide another
possible implementation strategy \cite{maslov2016}. Such constructions may reduce certain gate costs by allowing additional relative phases during the computation. However, any phase differences introduced by these implementations must be appropriately cancelled or compensated to preserve the coherence of the projected state.

The choice of decomposition therefore depends on the available quantum hardware and its resource constraints. Provided that the resulting circuit implements the required coherent marking operation, the mathematical action of the projection protocol remains unchanged.

\section{Rotation-Based Interference Projection} \label{sec:rotation_based_interference}

\subsection{Underlying Principle}

The second projection protocol approaches the state-projection problem from a fundamentally different perspective. Rather than coherently identifying the reference-state component through reversible marking operations, the protocol removes the undesired component by exploiting destructive quantum interference between the input state and an independently prepared copy of the reference state. The projection is therefore achieved by coherent amplitude cancellation rather than by explicit state discrimination.

The interference protocol assumes reproducible, coherent controlled implementations of the input-state and reference-state preparation circuits. The calibrated phase is relative to these circuit implementations; it is not an absolute phase of either state. The ideal-circuit equations below assume that the controlled
implementations introduce no additional relative branch-phase
offset beyond the programmable phase $\gamma$. If a fixed offset
is present, the calibration equations retain their form after
replacing $\varphi$ with the effective interferometric phase,
provided the offset remains stable during calibration and
projection. Unpredictable changes in their relative phase between runs reduce the calibration signal and may prevent exact cancellation. Thus, the construction as stated requires controlled access to state preparation unitaries; access only to copies of an otherwise unknown input state is insufficient.

Let the input state be

\begin{equation}
\ket{\psi}
=
\alpha\ket{\phi}
+
\ket{\psi_\perp},
\end{equation}
where

\begin{equation}
\braket{\phi}{\psi_\perp}=0,
\end{equation}
and let

\begin{equation}
\ket{\phi}=U\ket{0^n}
\end{equation}
denote the known reference state that is to be removed. 
For the interference construction, it is additionally assumed that the input state can be prepared coherently in the corresponding ancilla branch, for example through a known preparation unitary $V$ satisfying
\begin{equation}
V\ket{0^n}=\ket{\psi}.
\end{equation}

Equivalently, the protocol may be implemented whenever a coherent state-loading procedure capable of generating the input and reference branches is available. The additional preparation capability is specific to the interference construction and is not required by the compute-mark-uncompute protocol once the input state is available on the data register.

If one could coherently generate the state $\alpha\ket{\phi}$, with the same complex amplitude as that appearing within the input state, then interference would naturally produce

\begin{equation}
\ket{\psi}-\alpha\ket{\phi}
=
\ket{\psi_\perp},
\end{equation}
thereby realizing the desired projection.

The principal challenge is preparing a reference contribution with the correct magnitude and relative phase. Unlike the compute-mark-uncompute protocol, the reference-state amplitude is not isolated coherently. Instead, its magnitude is estimated through computational-basis measurements after applying the inverse preparation unitary $U^\dagger$, which maps the reference state onto the computational basis state $\ket{0^n}$. Repeated measurements of this basis state provide an estimate of the overlap magnitude

\begin{equation}
|\alpha|
=
|\braket{\phi}{\psi}|.
\end{equation}

An ancilla-assisted interference circuit is subsequently constructed in which the input state and a coherently prepared reference state occupy complementary branches of a superposition. A suitable single-qubit rotation performed on the ancillary qubit controls the relative weighting of the two branches, allowing the prepared reference state to subtract coherently from the corresponding component of the input state. Following interference, postselection of the appropriate ancilla outcome ideally removes the reference-state contribution while preserving every component orthogonal to it.

Successful cancellation requires that the independently prepared reference state possess the same relative phase as the corresponding component embedded within the input state. In certain applications this phase relationship may already be known through the state-preparation procedure itself or through prior characterization. More generally, however, the relative phase need not be known a priori. In such cases, the interference protocol may be combined with an adaptive calibration procedure that estimates the residual reference-state component after projection and iteratively updates the prepared reference phase until destructive interference is achieved. Consequently, the protocol does not fundamentally rely upon prior knowledge of the overlap phase but instead permits the required phase relationship to be established through repeated calibration.

Compared with the compute-mark-uncompute construction, the present protocol avoids a potentially ancilla-intensive multi-controlled marking operation by replacing coherent state marking with overlap estimation and interference. The resulting algorithm therefore represents a complementary operating point in the trade-off between quantum hardware resources and measurement overhead. Architectures with limited ancillary qubits that permit repeated circuit executions may therefore benefit from the interference-based approach, whereas fault-tolerant architectures with abundant logical ancillas may favor the compute-mark-uncompute realization analyzed in the previous section.

The following subsections develop the corresponding interference circuit, derive its mathematical evolution, and analyze the adaptive phase-calibration procedure required to realize coherent cancellation in the general case.

\subsection{Overlap Magnitude Estimation}

The rotation-based interference protocol requires knowledge of the magnitude of the overlap between the input state and the reference state. Unlike the compute-mark-uncompute protocol, which never explicitly determines this quantity, the interference protocol must first estimate the coefficient governing the contribution of the reference state within the input state. This overlap magnitude subsequently determines the interference condition required to cancel the undesired component.

Let the input state be

\begin{equation}
\ket{\psi}
=
\alpha\ket{\phi}
+
\ket{\psi_\perp},
\end{equation}
where

\begin{equation}
\braket{\phi}{\psi_\perp}=0,
\end{equation}
and

\begin{equation}
\ket{\phi}
=
U\ket{0^n}.
\end{equation}

Applying the inverse preparation unitary to the input state gives

\begin{equation}
U^\dagger\ket{\psi}
=
\alpha\ket{0^n}
+
U^\dagger\ket{\psi_\perp}.
\end{equation}

Since $U$ is unitary,

\begin{equation}
\bra{0^n}U^\dagger\ket{\psi_\perp}
=
\braket{\phi}{\psi_\perp}
=
0,
\end{equation}
implying that the computational basis state $\ket{0^n}$ contains precisely the contribution arising from the reference-state component.

Repeated computational-basis measurements after applying $U^\dagger$ therefore estimate the probability

\begin{equation}
P(0^n)
=
|\bra{0^n}U^\dagger\ket{\psi}|^2
=
|\alpha|^2.
\end{equation}

The overlap magnitude is consequently obtained as

\begin{equation}
|\alpha|
=
\sqrt{P(0^n)}.
\end{equation}

This procedure requires only repeated execution of the quantum circuit followed by measurements in the computational basis and therefore avoids the need for more general overlap-estimation techniques or complete quantum state tomography. Furthermore, because only the probability associated with a single computational basis state is required, the estimation procedure is straightforward to implement on gate-model quantum hardware.

It is important to note that computational-basis measurements determine only the magnitude of the overlap coefficient. In general,

\begin{equation}
\alpha
=
|\alpha|e^{i\varphi},
\end{equation}
where the relative phase

\begin{equation}
\varphi
=
\arg\!\left(\braket{\phi}{\psi}\right)
\end{equation}
cannot be recovered from the computational-basis probabilities
used in this initial overlap-magnitude measurement alone. Consequently, while the above procedure completely determines the interference amplitude required for coherent cancellation, it does not determine the phase relationship between the prepared reference state and the corresponding component embedded within the input state.

When the relative phase is known from the state-preparation procedure or from prior characterization, the overlap magnitude obtained above is sufficient to configure the interference protocol directly. More generally, however, the unknown phase must also be determined. As will be shown in the following subsection, this may be accomplished through an adaptive interference procedure that iteratively calibrates the phase of the prepared reference state until the residual overlap with the target state is minimized, thereby achieving coherent cancellation without requiring complete reconstruction of the input state.

\subsection{Interference-Based Projection Circuit}

Having estimated the overlap magnitude, we next construct a circuit that coherently cancels the reference-state component through interference. The central idea is to prepare the input state and an independently generated copy of the reference state in separate branches of an ancilla-controlled superposition, following which a suitable ancilla rotation produces the desired linear combination.

Let the reference state be

\begin{equation}
\ket{\phi}=U\ket{0^n},
\end{equation}
and let the input state be

\begin{equation}
\ket{\psi}=\alpha\ket{\phi}+\ket{\psi_\perp},
\end{equation}
where

\begin{equation}
\alpha=|\alpha|e^{i\varphi}.
\end{equation}

The quantum circuit begins with an $(n+1)$-qubit register initialized as

\begin{equation}
\ket{0^n}\ket{0}_A.
\end{equation}

A Hadamard gate is first applied to the ancilla, producing

\begin{equation}
\frac{1}{\sqrt{2}}
\left(
\ket{0^n}\ket{0}_A
+
\ket{0^n}\ket{1}_A
\right).
\end{equation}

The system register is then prepared conditionally on the ancilla state. The branch corresponding to $\ket{0}_A$ is transformed into the input state $\ket{\psi}$ using unitary $V$, while the branch corresponding to $\ket{1}_A$ is transformed using unitary $U$ along with known phase $\gamma$ into the reference state $e^{i\gamma}\ket{\phi}$, where $\gamma$ denotes a controllable phase applied during preparation of the reference state. The resulting joint state is therefore

\begin{equation}
\frac{1}{\sqrt2} \left(\ket{\psi}\ket{0}_A + e^{i\gamma}\ket{\phi}\ket{1}_A \right).
\end{equation}

A single-qubit rotation $R_y(\theta)$ is subsequently applied to the ancillary qubit. Choosing the rotation angle according to
\begin{equation}
\tan\frac{\theta}{2}=|\alpha|,
\end{equation}
the rotation weights the two coherent branches such that the reference-state contribution in the postselected branch has the same magnitude as the corresponding component of the input state.

The joint quantum state becomes

\begin{equation}
\frac{\cos(\theta/2)}{\sqrt2}
\left[
\left(
\ket{\psi}
-
|\alpha|e^{i\gamma}\ket{\phi}
\right)
\ket{0}_A
+
\left(
|\alpha|\ket{\psi}
+
e^{i\gamma}\ket{\phi}
\right)
\ket{1}_A
\right].
\end{equation}

The ancilla is finally measured in the computational basis. Conditioned upon obtaining the outcome $\ket{0}_A$, the system register collapses to

\begin{equation}
\ket{\psi}
-
|\alpha|e^{i\gamma}\ket{\phi},
\end{equation}
up to normalization. The rotation condition and the resulting interference relation follow directly from the single-qubit action of $R_y(\theta)$.

The success of the interference protocol therefore depends entirely upon the phase relationship between the independently prepared reference state and the corresponding component contained within the input state. If

\begin{equation}
\gamma=\varphi,
\end{equation}
then

\begin{equation}
|\alpha|e^{i\gamma}
=
\alpha,
\end{equation}
and the postselected state reduces to

\begin{equation}
\ket{\psi}-\alpha\ket{\phi}
=
\ket{\psi_\perp},
\end{equation}
which is precisely the desired orthogonal projection.

Conversely, if the applied phase differs from the true overlap phase, cancellation is incomplete and a residual reference-state component remains within the postselected state. The magnitude of this residual provides information regarding the phase mismatch between the prepared reference state and the corresponding component embedded within the input state. Consequently, the interference circuit itself naturally provides the information required to calibrate the reference phase.

The interference-based projection circuit therefore converts the projection problem into one of coherent amplitude matching. Once both the overlap magnitude and the relative phase have been correctly established, destructive interference removes the undesired component while leaving every orthogonal component unchanged. The following subsection develops an adaptive calibration procedure for determining the required reference phase directly from repeated executions of the interference protocol.

In panel (b) of Figure~\ref{fig:protocol_overview}, the open and filled controls apply $V$ and $U$ when the ancilla is in $\ket{0}_A$ and $\ket{1}_A$, respectively. The gates $P(\gamma)$ and $R_y(\theta)$ set the relative phase and weight of the branches. This panel shows the final projection run, with $\theta$ set from the overlap-magnitude estimate and $\gamma$ determined by phase calibration. Under exact calibration, postselecting $\ket{0}_A$ leaves the data register in the normalized component of $\ket{\psi}$ orthogonal to $\ket{\phi}$.

\subsection{Adaptive Phase Calibration}

The interference-based projection protocol requires the prepared
reference state to have the same relative phase as the corresponding
component of the input state. We first consider an adaptive
calibration procedure based on measuring the residual overlap
between the postselected state and the reference state.

Let the input state be

\begin{equation}
\ket{\psi}
=
r e^{i\varphi}\ket{\phi}
+
\ket{\psi_\perp},
\end{equation}
where

\begin{equation}
r=|\alpha|=|\braket{\phi}{\psi}|,
\qquad
\braket{\phi}{\psi_\perp}=0,
\qquad
\|\psi_\perp\|^2=1-r^2.
\end{equation}

Here, $r$ is the overlap magnitude determined from the original
input state, and $\varphi$ is the unknown overlap phase. The
reference state is prepared using a known unitary $U$ satisfying

\begin{equation}
U\ket{0^n}=\ket{\phi}.
\end{equation}

The interference circuit uses the controllable reference phase
$\gamma$ and an ancilla rotation satisfying

\begin{equation}
\tan\frac{\theta}{2}=r.
\end{equation}

Conditioned upon selecting the projection ancilla in the state
$\ket{0}_A$, the unnormalized data-register state is proportional to

\begin{equation}
r\left(e^{i\varphi}-e^{i\gamma}\right)\ket{\phi}
+
\ket{\psi_\perp}.
\end{equation}

The corresponding normalized postselected state is therefore

\begin{equation}
\ket{\chi_\gamma}
=
\frac{
r\left(e^{i\varphi}-e^{i\gamma}\right)\ket{\phi}
+
\ket{\psi_\perp}
}{
\sqrt{
1-r^2+r^2|e^{i\varphi}-e^{i\gamma}|^2
}
}.
\end{equation}

\paragraph{Residual-overlap measurement.}

During each calibration run, apply $U^\dagger$ to the data
register and record both the data-register and ancilla outcomes.
Since
\begin{equation}
U^\dagger\ket{\phi}=\ket{0^n},
\end{equation}
the outcome $\ket{0^n}$ identifies the component along the
reference state. To measure its probability in the postselected
state, consider only runs with ancilla outcome $0_A$. Thus,
\begin{equation}
\boxed{
P_{\mathrm{res}}(\gamma)
=
P(0^n\mid 0_A;\gamma)
=
\frac{P(0^n,0_A;\gamma)}{P(0_A;\gamma)}.
}
\label{eq:conditional_residual_probability}
\end{equation}

The same probability can be calculated from the normalized
postselected state $\ket{\chi_\gamma}$:
\begin{equation}
\boxed{
P_{\mathrm{res}}(\gamma)
=
\left|\bra{0^n}U^\dagger\ket{\chi_\gamma}\right|^2
=
\frac{
r^2|e^{i\varphi}-e^{i\gamma}|^2
}{
1-r^2+r^2|e^{i\varphi}-e^{i\gamma}|^2
}.
}
\label{eq:residual_calibration_probability}
\end{equation}

The denominator in this expression already accounts for
normalization after ancilla postselection. This procedure requires
$U^\dagger$ and data-register measurements during phase calibration,
but does not require complete quantum-state tomography.

For $0\leq r<1$, under the ideal interference model, the fidelity of the normalized postselected state with the desired projected state is
\begin{equation}
\boxed{
F(\gamma)
=
\left|\braket{\widetilde{\psi}_\perp}{\chi_\gamma}\right|^2
=
1-P_{\mathrm{res}}(\gamma)
=
1-\frac{P(0^n,0_A;\gamma)}{P(0_A;\gamma)}
=
\frac{1-r^2}{
1+r^2-2r^2\cos{(\varphi - \gamma)}
}.
}
\label{eq:residual_measurement_fidelity}
\end{equation}

\paragraph{Phase estimation and calibration.}

The calibration begins with the initial phase setting

\begin{equation}
\gamma=0.
\end{equation}

The value of $P_{\mathrm{res}}(0)$ is obtained from the measured joint and ancilla-outcome frequencies using Eq.~\eqref{eq:conditional_residual_probability}. For this setting, Eq.~\eqref{eq:residual_calibration_probability}
becomes

\begin{equation}
P_{\mathrm{res}}(0)
=
\frac{
r^2|e^{i\varphi}-1|^2
}{
1-r^2+r^2|e^{i\varphi}-1|^2
}.
\end{equation}

Using

\begin{equation}
|e^{i\varphi}-1|^2
=
4\sin^2\frac{\varphi}{2},
\end{equation}
the magnitude of the overlap phase is obtained as

\begin{equation}
\boxed{
|\varphi|
=
2\sin^{-1}
\left[
\frac{1}{2r}
\sqrt{
\frac{
P_{\mathrm{res}}(0)(1-r^2)
}{
1-P_{\mathrm{res}}(0)
}
}
\right].
}
\label{eq:residual_phase_magnitude}
\end{equation}

This expression determines the principal phase magnitude
for $0<r<1$.

If the initial residual probability is already below a
prescribed convergence tolerance, the calibration procedure
terminates without further phase adjustments.

Otherwise, the two candidate phase settings

\begin{equation}
\gamma=+|\varphi|
\end{equation}

and

\begin{equation}
\gamma=-|\varphi|
\end{equation}
are tested. The candidate producing the smaller residual-overlap
probability is selected. When the candidates are tested
sequentially, the procedure terminates as soon as the
convergence criterion is satisfied, without necessarily
evaluating both candidates.

More generally, the phase may be refined using an adaptive
search or feedback procedure that minimizes
$P_{\mathrm{res}}(\gamma)$. The reference phase is determined
modulo $2\pi$, and the particular optimization procedure is
not fundamental to the projection operation.

\paragraph{Successful calibration.}

At exact phase matching,

\begin{equation}
\gamma=\varphi\pmod{2\pi},
\end{equation}
the residual reference-state component vanishes,

\begin{equation}
P_{\mathrm{res}}(\gamma)=0.
\end{equation}

The postselected data-register state is then proportional to

\begin{equation}
\ket{\psi}
-
r e^{i\varphi}\ket{\phi}
=
\ket{\psi}
-
\alpha\ket{\phi}
=
\ket{\psi_\perp}.
\end{equation}

Thus, once the phase has been calibrated, a coherent execution
of the interference circuit followed by ancilla postselection
produces the desired orthogonal projection, without requiring
data-register measurement during the final state-filtering run.

\subsection{Ancilla-Only Phase Calibration}
\label{sec:ancilla_only_phase}

An alternative phase-calibration procedure obtains the required
phase information directly from measurements of the projection
ancilla, without applying $U^\dagger$ or measuring the data
register during the calibration loop.

As in the preceding method, the overlap magnitude

\begin{equation}
r=|\alpha|=|\braket{\phi}{\psi}|
\end{equation}
is first estimated from the original input state by applying
$U^\dagger$ and measuring the probability of obtaining
$\ket{0^n}$. This initial estimation is common to both
calibration methods. The ancilla-only measurement requirement
applies specifically to the subsequent phase-calibration
experiments.

\paragraph{Interference state and ancilla probability.}

Consider the decomposition

\begin{equation}
\ket{\psi}
=
r e^{i\varphi}\ket{\phi}
+
\ket{\psi_\perp},
\end{equation}
with

\begin{equation}
\braket{\phi}{\psi_\perp}=0,
\qquad
\|\psi_\perp\|^2=1-r^2.
\end{equation}

For $r>0$, the joint state following ancilla-controlled state
preparation and the single-qubit rotation $R_y(\theta)$ becomes

\begin{align}
\ket{\Psi(\gamma)}
={}&
\frac{\cos(\theta/2)}{\sqrt{2}}
\left[
\left(
r e^{i\varphi}
-
\tan\frac{\theta}{2}e^{i\gamma}
\right)\ket{\phi}
+
\ket{\psi_\perp}
\right]\ket{0}_A
\nonumber\\
&+
\frac{\sin(\theta/2)}{\sqrt{2}}
\left[
\left(
r e^{i\varphi}
+
\cot\frac{\theta}{2}e^{i\gamma}
\right)\ket{\phi}
+
\ket{\psi_\perp}
\right]\ket{1}_A.
\label{eq:ancilla_cal_joint_state}
\end{align}

The rotation angle is chosen according to

\begin{equation}
\tan\frac{\theta}{2}=r,
\end{equation}
which gives

\begin{equation}
\cos^2\frac{\theta}{2}
=
\frac{1}{1+r^2}.
\end{equation}

Unlike the residual-overlap method, the present procedure
measures only the projection ancilla. Using the orthogonality
of $\ket{\phi}$ and $\ket{\psi_\perp}$, the unconditional
probability of obtaining the ancilla outcome $\ket{0}_A$ is

\begin{align}
P_{0_A}(\gamma)
&=
\frac{\cos^2(\theta/2)}{2}
\left[
r^2|e^{i\varphi}-e^{i\gamma}|^2
+
1-r^2
\right]
\nonumber\\
&=
\boxed{
\frac{
1+r^2-2r^2\cos(\varphi-\gamma)
}{
2(1+r^2)
}
}.
\label{eq:ancilla_only_probability}
\end{align}

At exact phase matching,

\begin{equation}
\gamma=\varphi\pmod{2\pi},
\end{equation}
this probability reaches its minimum value,

\begin{equation}
\boxed{
P_{0_A}^{\mathrm{ideal}}
=
\frac{1-r^2}{2(1+r^2)}.
}
\label{eq:ancilla_only_minimum}
\end{equation}

The difference between the measured probability and this
minimum is

\begin{equation}
\boxed{
P_{0_A}(\gamma)-P_{0_A}^{\mathrm{ideal}}
=
\frac{2r^2}{1+r^2}
\sin^2
\left(
\frac{\varphi-\gamma}{2}
\right)
\geq 0.
}
\label{eq:ancilla_only_excess}
\end{equation}

Thus, minimizing the ancilla probability is equivalent to
minimizing the phase mismatch in the ideal interference
circuit.

\paragraph{Phase estimation and calibration.}

The procedure begins with the initial phase setting

\begin{equation}
\gamma=0.
\end{equation}

Equation~\eqref{eq:ancilla_only_probability} then becomes

\begin{equation}
P_{0_A}(0)
=
\frac{
1+r^2-2r^2\cos\varphi
}{
2(1+r^2)
}.
\end{equation}

For $r>0$, this expression can be inverted to obtain

\begin{equation}
\boxed{
\cos\varphi
=
\frac{
(1+r^2)[1-2P_{0_A}(0)]
}{
2r^2
}.
}
\label{eq:ancilla_only_phase_cosine}
\end{equation}

Consequently, the principal phase magnitude is

\begin{equation}
\boxed{
|\varphi|
=
\cos^{-1}
\left[
\frac{
(1+r^2)[1-2P_{0_A}(0)]
}{
2r^2
}
\right].
}
\label{eq:ancilla_only_phase_magnitude}
\end{equation}

Here, $|\varphi|\in[0,\pi]$. Under finite-shot sampling,
the estimated inverse-cosine argument may lie slightly
outside $[-1,1]$; it may then be clipped to the physical
interval while retaining the corresponding estimation
uncertainty.

The calibration procedure compares the measured ancilla
probability with the ideal value in
Eq.~\eqref{eq:ancilla_only_minimum}.

If the initial setting $\gamma=0$ satisfies the prescribed
convergence tolerance, no further calibration is required.
Otherwise, the candidate phase

\begin{equation}
\gamma=+|\varphi|
\end{equation}
is tested. If this setting does not satisfy the convergence
criterion, the alternative candidate

\begin{equation}
\gamma=-|\varphi|
\end{equation}
is tested.

The candidate whose measured $P_{0_A}(\gamma)$ is closest
to $P_{0_A}^{\mathrm{ideal}}$ is selected. Additional
refinement or parallel testing of the candidate phases may
also be employed.

Once the phase is calibrated, the final coherent
state-filtering run uses the selected reference phase and
postselects the projection ancilla in the state $\ket{0}_A$.
No data-register measurement is required during this
final projection.

\paragraph{Relationship to residual-overlap calibration.}

During ancilla-only phase calibration, the measured quantity is
$P_{0_A}(\gamma)$. In the ideal circuit, the selected ancilla branch
contains orthogonal contributions from $\ket{\psi_\perp}$ and the
remaining component along $\ket{\phi}$. Their probabilities add, so
Eqs.~\eqref{eq:ancilla_only_probability}
and~\eqref{eq:ancilla_only_minimum} give
\begin{equation}
P_{0_A}(\gamma)
=
P_{0_A}^{\mathrm{ideal}}
+
\frac{
r^2|e^{i\varphi}-e^{i\gamma}|^2
}{
2(1+r^2)
}.
\end{equation}

The first term is the contribution from the desired orthogonal
component; the second is the contribution from the residual
reference-state component. Dividing the latter by the total
probability of selecting the ancilla branch gives its probability
in the normalized postselected state:
\begin{equation}
\boxed{
P_{\mathrm{res}}(\gamma)
=
\frac{
P_{0_A}(\gamma)-P_{0_A}^{\mathrm{ideal}}
}{
P_{0_A}(\gamma)
}
=
1-
\frac{
P_{0_A}^{\mathrm{ideal}}
}{
P_{0_A}(\gamma)
}.
}
\label{eq:ancilla_residual_equivalence}
\end{equation}

Thus, once the overlap magnitude $r$ is known, the residual
probability can be inferred from ancilla measurements alone
during phase calibration.

For $0\leq r<1$, define the ideal normalized projected state
\begin{equation}
\ket{\widetilde{\psi}_\perp}
=
\frac{\ket{\psi_\perp}}{\sqrt{1-r^2}}.
\end{equation}
Because the ideal postselected state $\ket{\chi_\gamma}$ contains
only the reference-state component and $\ket{\psi_\perp}$, its
fidelity with the desired projected state is
\begin{equation}
\boxed{
F(\gamma)
=
\left|\braket{\widetilde{\psi}_\perp}{\chi_\gamma}\right|^2
=
1-P_{\mathrm{res}}(\gamma)
=
\frac{
P_{0_A}^{\mathrm{ideal}}
}{
P_{0_A}(\gamma)
} 
=
\frac{
1-r^2
}{
1+r^2-2r^2\cos(\varphi-\gamma)
}.
}
\label{eq:ancilla_only_fidelity}
\end{equation}

These relations assume an accurate overlap-magnitude estimate
and ideal coherent preparation and rotation. Additional hardware
errors can affect the output state without being captured by the
ancilla probability, so the inferred fidelity is an ideal-model
estimate rather than device-independent certification.

\paragraph{Optional direct signed-phase reconstruction.}

The phase-sign ambiguity in
Eq.~\eqref{eq:ancilla_only_phase_magnitude} may alternatively
be resolved using two ancilla-only experiments with reference
phases

\begin{equation}
\gamma=0,
\qquad
\gamma=\frac{\pi}{2}.
\end{equation}

From Eq.~\eqref{eq:ancilla_only_probability}, these settings
give

\begin{align}
\cos\varphi
&=
\frac{
(1+r^2)[1-2P_{0_A}(0)]
}{
2r^2
},
\\
\sin\varphi
&=
\frac{
(1+r^2)[1-2P_{0_A}(\pi/2)]
}{
2r^2
}.
\end{align}

The signed phase is consequently reconstructed as

\begin{equation}
\boxed{
\varphi
=
\operatorname{atan2}
(\sin\varphi,\cos\varphi)
\pmod{2\pi}.
}
\label{eq:ancilla_only_atan2}
\end{equation}

A final ancilla-only verification may be performed at the
estimated phase if required. This two-setting procedure
is an alternative to sequentially testing the positive and
negative candidate phases.

\paragraph{Limiting cases.}

For $r=0$, the input state is already orthogonal to the
reference state. The overlap phase is undefined, and phase
calibration is unnecessary. For $r=1$, the orthogonal component vanishes, and no normalized projected output exists.

When $r$ is small but nonzero, the phase-dependent variation
of $P_{0_A}(\gamma)$ is proportional to $r^2$, making the
phase increasingly difficult to resolve under finite-shot
sampling. The corresponding statistical limitations are
discussed further in Section~\ref{sec:noise_and_error}.

\begin{figure}[H]
\centering
\includegraphics[width=\textwidth]{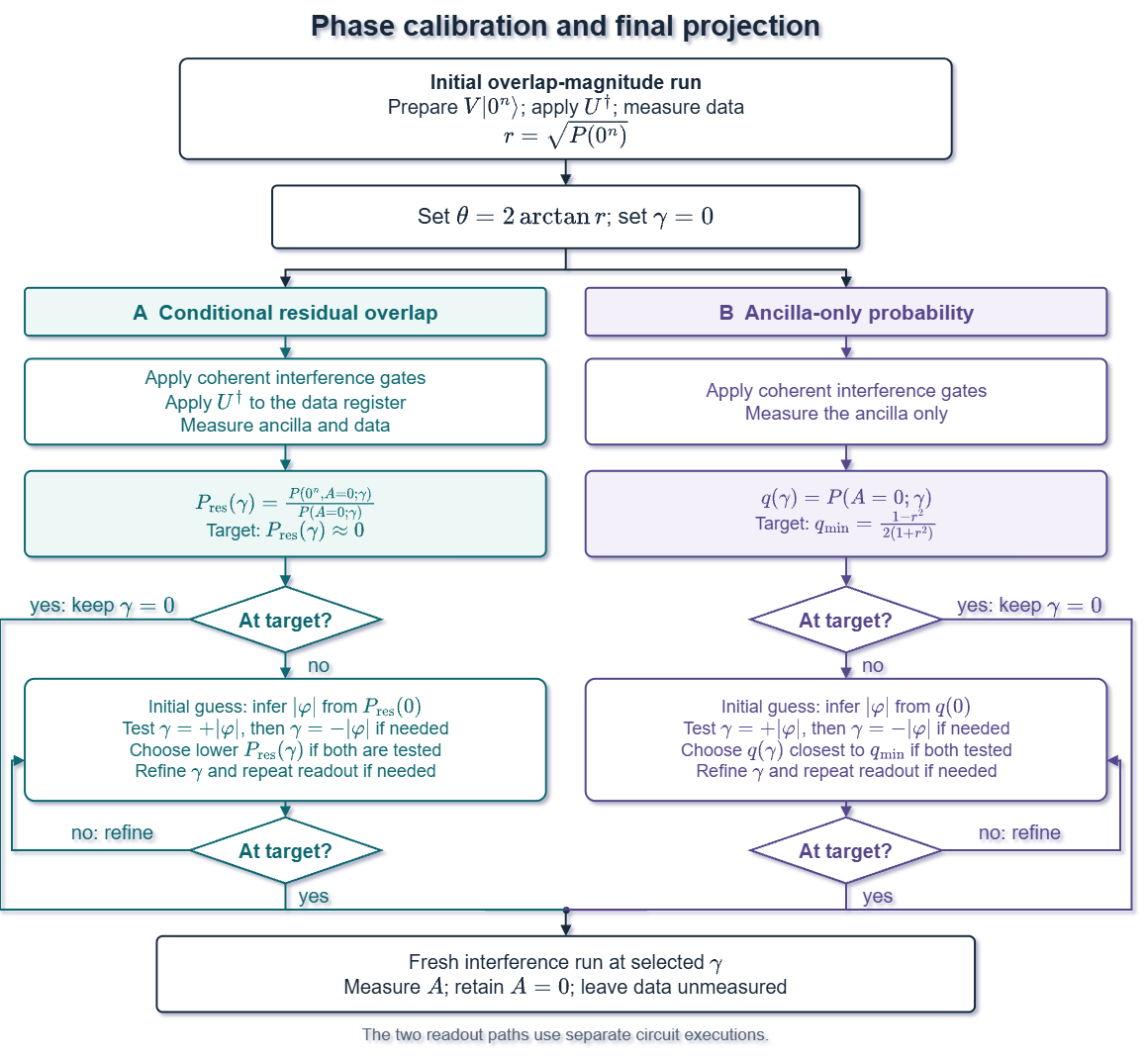}
\caption{Phase calibration for the interference construction. Both approaches first estimate $r$ using $U^\dagger$ and data-register measurements. Subsequent residual-overlap calibration measures the ancilla and data register, whereas ancilla-only calibration measures only the ancilla. The target comparisons use a prescribed tolerance under finite-shot sampling. After selecting a phase, a fresh circuit execution produces the projected state by postselecting $A=0$ without measuring the data register. For $r=0$, phase calibration is unnecessary; for $r=1$, there is no nonzero orthogonal output. The optional ancilla-only quadrature setting $\gamma=\pi/2$ is an alternative to sequential sign testing and is not shown.}
\label{fig:phase_calibration_flow}
\end{figure}

Figure~\ref{fig:phase_calibration_flow} summarizes the shared overlap-magnitude estimate and the two alternative phase-calibration approaches. The circuits $V$ and $U$ prepare the input and reference states, respectively, from $\ket{0^n}$; applying $U^\dagger$ after $V$ gives the overlap magnitude $r$ and sets the ancilla rotation angle $\theta$. The adjustable phase $\gamma$ is then calibrated either from the conditional residual probability $P_{\mathrm{res}}(\gamma)$, which requires data-register measurements, or from the ancilla-outcome probability $q(\gamma)$ alone. Here $A=0$ denotes the selected ancilla outcome, $q_{\min}$ is its probability under exact cancellation, and $\varphi$ is the unknown overlap phase whose possible signs are tested. Once a phase setting is accepted, a fresh run postselects $A=0$ while leaving the data register unmeasured.

\subsection{Tomography-Based Phase Recovery}

An alternative to adaptive phase calibration is to obtain the
required overlap-phase information through an independent
state-characterization procedure. Quantum state tomography
provides methods for reconstructing the amplitudes and relative
phases of quantum states \cite{paris2004,james2001}. However,
since conventional tomography determines a pure state only up
to an overall phase, recovering the phase required for coherent
interference additionally assumes a consistent phase reference
between the input and reference-state preparations.

Let

\begin{equation}
\alpha=\braket{\phi}{\psi}
=|\alpha|e^{i\varphi},
\qquad
\ket{\phi}=U\ket{0^n}.
\end{equation}

If the phase $\varphi$ is obtained through an appropriate
phase-referenced characterization procedure, it may be used
directly in the interference circuit. Preparing the reference
branch with phase $\gamma=\varphi$ and applying the ancilla
rotation

\begin{equation}
\tan\frac{\theta}{2}=|\alpha|
\end{equation}
gives, upon postselection of the projection ancilla in
$\ket{0}_A$, the data-register state

\begin{equation}
\ket{\psi}
-
|\alpha|e^{i\varphi}\ket{\phi}
=
\ket{\psi}-\alpha\ket{\phi}
=
\ket{\psi_\perp},
\end{equation}
up to normalization.

This approach may be useful when suitable state-characterization
information is already available. However, general quantum
state tomography can require additional measurement settings
and classical processing \cite{paris2004,james2001,gross2010,haah2017}. Its practical
cost relative to adaptive phase calibration depends on the
particular characterization procedure employed. The
interference-based projection circuit itself remains unchanged;
only the method used to determine the required reference
phase differs.

\subsection{Correctness Proof}

We now establish the correctness of the rotation-based interference projection protocol.

\paragraph{Theorem.}

Let

\begin{equation}
\ket{\psi}
=
\alpha\ket{\phi}
+
\ket{\psi_\perp},
\end{equation}
where

\begin{equation}
\braket{\phi}{\psi_\perp}=0,
\end{equation}
and let

\begin{equation}
\alpha
=
|\alpha|e^{i\varphi}.
\end{equation}

Suppose the overlap magnitude $|\alpha|$ has been estimated correctly and the prepared reference state possesses the phase

\begin{equation}
e^{i\varphi}\ket{\phi}.
\end{equation}

Then, conditioned upon successful postselection of the projection ancilla, the rotation-based interference protocol produces

\begin{equation}
\frac{(I-\ket{\phi}\bra{\phi})\ket{\psi}}
{\sqrt{1-|\alpha|^2}},
\end{equation}
provided that $|\alpha|<1$.

\paragraph{Proof.}

Following construction of the ancilla-assisted interference state and application of the rotation

\begin{equation}
R_y(\theta),
\qquad
\tan\frac{\theta}{2}=|\alpha|.
\end{equation}
the postselected branch corresponding to measurement outcome $\ket{0}_A$ is

\begin{equation}
\ket{\psi}
-
|\alpha|e^{i\gamma}
\ket{\phi},
\end{equation}
up to an overall normalization factor, where $\gamma$ denotes the phase applied to the prepared reference state.

When phase calibration has converged,

\begin{equation}
\gamma=\varphi,
\end{equation}
and therefore

\begin{equation}
|\alpha|e^{i\gamma}
=
|\alpha|e^{i\varphi}
=
\alpha.
\end{equation}

The postselected state consequently becomes

\begin{equation}
\ket{\psi}
-
\alpha\ket{\phi}
=
\ket{\psi_\perp}
=
(I-\ket{\phi}\bra{\phi})\ket{\psi}.
\end{equation}

Since

\begin{equation}
\braket{\psi_\perp}{\psi_\perp}
=
1-|\alpha|^2,
\end{equation}
the normalized output is

\begin{equation}
\frac{\ket{\psi_\perp}}
{\sqrt{1-|\alpha|^2}}
=
\frac{(I-\ket{\phi}\bra{\phi})\ket{\psi}}
{\sqrt{1-|\alpha|^2}},
\end{equation}
which is precisely the desired orthogonal projection.

Therefore, provided that the overlap magnitude and relative phase have both been determined correctly, the interference protocol exactly projects the input state onto the subspace orthogonal to the reference state.

\hfill$\square$

Unlike the compute-mark-uncompute protocol, the correctness of the present construction depends upon successful determination of the overlap phase. Errors in the estimated phase produce incomplete destructive interference, leaving a residual reference-state component in the postselected state. Consequently, projection accuracy depends on how accurately the overlap phase is recovered, whether through conditional residual-overlap calibration, ancilla-only probability measurements, quantum state tomography, or another suitable technique.

\subsection{Resource Requirements}

The rotation-based interference projection protocol achieves orthogonal projection through coherent interference rather than coherent state marking. Consequently, its resource requirements differ from those of the compute-mark-uncompute protocol, replacing the multi-controlled marking operation with controlled state preparation, overlap estimation and, when necessary, iterative phase calibration.

For an $n$-qubit input state, the protocol requires an $n$-qubit system register together with a single ancillary qubit used to construct the interference superposition and perform postselection. The interference protocol requires no dedicated multi-controlled marking operation and therefore requires only one projection ancilla beyond the $n$-qubit data register. Excluding any ancillary qubits internal to the synthesis of the controlled state-preparation circuits, the projection-specific qubit requirement is therefore

\begin{equation}
N_{\mathrm{qubits}}^{(\mathrm{proj})}=n+1.
\end{equation}

The procedure consists of an initial overlap-magnitude estimation using $U^\dagger$ and data-register measurements, followed by one or more ancilla-assisted interference experiments. During the original residual-overlap calibration procedure, each experiment additionally uses $U^\dagger$ and a data-register measurement. During ancilla-only calibration, the repeated experiments require neither operation; only the projection ancilla is measured. The final state-filtering circuit uses coherent input/reference branch preparation, a single-qubit rotation, and ancilla postselection. Let $D_{\mathrm{ctrl}}(V)$ and $D_{\mathrm{ctrl}}(U)$ denote the depths of implementing $V$ controlled on the ancilla state $\ket{0}_A$ and $U$ controlled on $\ket{1}_A$, respectively. For a direct sequential implementation, the depth of one interference experiment may be written schematically as

\begin{equation}
D_{\mathrm{INT}}
=
D_{\mathrm{ctrl}}(V)
+
D_{\mathrm{ctrl}}(U)
+
O(1),
\end{equation}

where the constant-depth contribution includes the ancilla Hadamard, phase gate, and single-qubit rotation. The depths of the controlled preparations need not equal those of the corresponding uncontrolled circuits.

Unlike the compute-mark-uncompute protocol, the present approach requires explicit estimation of the overlap magnitude

\begin{equation}
|\alpha|
=
|\braket{\phi}{\psi}|,
\end{equation}
which introduces additional measurement overhead. Furthermore, when the overlap phase is not known a priori, repeated executions of the interference circuit may be required to determine the phase producing optimal destructive interference. The total number of executions includes initial magnitude-estimation shots, calibration shots at the tested phase settings, and final projection attempts.

When the ancilla-only calibration scheme is used, repeated reference-state inverse preparation and data-register readout are eliminated from the phase-calibration stage, although the initial overlap-magnitude estimation remains unchanged. If tomography-based phase recovery is employed instead, the measurement burden depends on the chosen tomography protocol. The interference-based projection algorithm is therefore compatible with different phase-recovery techniques, with distinct circuit-depth, readout, and statistical trade-offs.

A principal advantage of the interference protocol is that its core construction needs only one projection ancilla, independent of system size, and avoids the multi-controlled marking gate. The compute-mark-uncompute protocol likewise has one projection ancilla but may require additional work ancillas depending on its gate decomposition. The actual hardware trade-off also depends on the overhead of controlled state preparation, overlap estimation, and phase recovery.

Collectively, the two protocols represent complementary operating points in the trade-off between ancillary-qubit usage, circuit depth, measurement complexity, and classical post-processing.

\section{Generalizations}\label{sec:generalizations}

The projection protocols discussed in this work can be extended
to remove components along multiple known reference states.
Consider a collection of mutually orthonormal states

\begin{equation}
\mathcal{S}
=
\{\ket{\phi_1},\ket{\phi_2},\ldots,\ket{\phi_m}\},
\end{equation}
spanning a subspace $\mathcal{V}$. The projector onto this
subspace is

\begin{equation}
P_{\mathcal{V}}
=
\sum_{k=1}^{m}
\ket{\phi_k}\bra{\phi_k},
\end{equation}
and the desired projection onto its orthogonal complement is

\begin{equation}
P_{\mathcal{V}}^\perp
=
I-P_{\mathcal{V}}.
\end{equation}

At the operator level, the rank-one projections can be applied
sequentially to remove the component along each reference state.
The compute-mark-uncompute construction can implement this
sequence on the postselected data register, assuming a known
preparation circuit for each reference state. Sequential use of
the interference construction additionally requires a controlled
preparation circuit for each intermediate postselected state.
Since the reference states are mutually orthogonal, the
corresponding projectors satisfy

\begin{equation}
\prod_{k=1}^{m}
\left(I-\ket{\phi_k}\bra{\phi_k}\right)
=
I-\sum_{k=1}^{m}\ket{\phi_k}\bra{\phi_k}.
\end{equation}

Consequently, upon successful postselection at each step,
the final normalized state is

\begin{equation}
\ket{\psi_{\perp\mathcal{V}}}
=
\frac{
(I-P_{\mathcal{V}})\ket{\psi}
}{
\sqrt{
\bra{\psi}(I-P_{\mathcal{V}})\ket{\psi}
}
},
\end{equation}
provided that the projected component has nonzero norm.

For non-orthogonal reference states, an orthonormal basis
for their span may first be constructed, after which the
same sequential procedure applies. Direct sequential
projection onto non-orthogonal states does not, in general,
produce the orthogonal projection onto the complement of
their collective span.

Such extensions may be relevant to applications requiring
orthogonality to multiple known states, including
excited-state calculations and quantum algorithms involving
subspace constraints. Their practical implementation costs
depend on the number of reference states and the resources
required for the individual projection operations.

\section{Comparison of the Two Protocols}
\label{sec:comparison}

The compute-mark-uncompute and rotation-based interference
protocols both implement projection onto the orthogonal
complement of a known reference state, but differ in their
implementation requirements. The compute-mark-uncompute
protocol uses reversible state preparation and multi-controlled
marking, without requiring prior knowledge of the overlap
magnitude or phase. Its resource requirements depend on the
chosen multi-controlled gate decomposition, particularly the
number of work ancillas, circuit depth, and gate complexity.

The rotation-based interference protocol instead employs
controlled state preparation and ancilla rotation to achieve
destructive interference. It avoids the multi-controlled marking
operation but requires estimation of the overlap magnitude
and calibration of the relative phase. These additional
measurements and circuit executions introduce statistical
uncertainties and calibration overhead. The ancilla-only
calibration variant avoids inverse reference-state preparation
and data-register measurements during repeated phase
calibration, although these operations are still required for
the initial overlap-magnitude estimation.

Table~\ref{tab:protocol_comparison} summarizes the principal differences in the constructions considered here. For the $n$-qubit data register, $V\ket{0^n}=\ket{\psi}$ prepares the input state, while $U\ket{0^n}=\ket{\phi}$ prepares the reference state; $U^\dagger$ reverses the latter preparation. The quantity $\alpha=\braket{\phi}{\psi}$ is their overlap, so $|\alpha|^2$ is the probability of projecting the input onto the reference state. The listed success probabilities assume ideal operations and, for the interference construction, exact calibration.

\begin{table}[H]
\centering
\small
\caption{Comparison of the two projection constructions. Work ancillas used to synthesize the stated operations are implementation-dependent.}
\label{tab:protocol_comparison}
\renewcommand{\arraystretch}{1.5}
\begin{tabular}{>{\raggedright\arraybackslash}p{0.19\textwidth}>{\raggedright\arraybackslash}p{0.32\textwidth}>{\raggedright\arraybackslash}p{0.34\textwidth}}
\hline
 & Compute-mark-uncompute & Phase calibrated interference \\
\hline
Final circuit & $V$, $U^\dagger$, multi-controlled marking, and $U$ & Branch-dependent state preparation and ancilla rotation \\
Calibration & None & Overlap-magnitude estimate and phase calibration \\
Projection ancilla & One & One \\
Ideal success probability & $1-|\alpha|^2$ & $(1-|\alpha|^2)/[2(1+|\alpha|^2)]$ \\
Circuit depth & Depends on the multi-controlled marking decomposition & Depends on the controlled state-preparation circuits \\
Phase-calibration iterations & None & May be required \\
\hline
\end{tabular}
\end{table}

Neither protocol is universally more resource-efficient.
Their relative costs depend on state-preparation complexity,
multi-controlled gate synthesis, available ancillas, circuit
depth, and measurement overhead. The choice between them is
therefore implementation-dependent, with both providing
alternative realizations of the same orthogonal projection. The rotation-based interference protocol may reduce circuit depth in some implementations, but requires overlap-magnitude estimation and phase calibration iterations.

\section{Noise and Error Analysis}
\label{sec:noise_and_error}

Practical implementations of the projection protocols are affected
by finite-shot sampling, imperfect gates, and measurement errors.
The interference-based protocol additionally depends on the
accuracy of overlap-magnitude estimation and phase calibration.
We briefly discuss these effects and compare the postselection
probabilities of the two protocols.

\subsection{Finite-Shot and Calibration Errors}

The compute-mark-uncompute protocol does not require overlap
estimation or phase calibration to perform the projection.
In contrast, the interference-based protocol estimates the
overlap magnitude and, when necessary, its relative phase
through repeated measurements.

For a measurement outcome occurring with probability $p$,
the estimator obtained from $N$ independent shots satisfies

\begin{equation}
\hat{p}=\frac{k}{N},
\qquad
\operatorname{Var}(\hat{p})
=\frac{p(1-p)}{N}.
\end{equation}

For the conditional residual probability, $N$ is the number of
shots retained after ancilla postselection; estimating the ancilla
outcome probability uses all shots.

Consequently, finite sampling introduces uncertainty into
the estimated overlap magnitude and the calibration phase.

For ancilla-only calibration, the phase information is
extracted from $P_{0_A}(\gamma)$, as derived in
Eq.~\eqref{eq:ancilla_only_probability}.
Its phase-dependent variation is proportional to
$r^2=|\alpha|^2$. Therefore, phase estimation becomes
increasingly sensitive to statistical fluctuations when
the initial overlap magnitude is small.

The estimated overlap magnitude also determines the ancilla
rotation angle and the expected minimum calibration
probability. Errors in this estimate can consequently
affect the accuracy of the final projection.
Ancilla-only calibration reduces the required measurement
operations but does not inherently eliminate finite-shot
statistical uncertainty.

\subsection{Gate Errors}

Both protocols depend on accurate state preparation and
coherent gate operations. The compute-mark-uncompute
protocol requires $U$, $U^\dagger$, and a multi-controlled
marking operation. Errors in these operations may affect
the resulting projected state.

The interference-based protocol avoids multi-controlled
marking but requires controlled state preparation and
an accurately implemented ancilla rotation. It also uses
$U^\dagger$ during initial overlap estimation and, for
residual-overlap calibration, during subsequent calibration
experiments. The ancilla-only alternative avoids this
additional use of $U^\dagger$ during phase calibration.

The relative impact of gate errors depends on the specific
circuit decompositions, gate fidelities, and hardware noise
model. Neither protocol is therefore guaranteed to provide
higher fidelity under general noise conditions.

\subsection{Phase Calibration Errors}

The compute-mark-uncompute protocol does not require
knowledge of the overlap phase. The interference-based
protocol, however, relies on accurate phase matching
to achieve destructive interference.

Let the true overlap coefficient be

\begin{equation}
\alpha=|\alpha|e^{i\varphi},
\end{equation}
and suppose the applied reference phase is

\begin{equation}
\gamma=\varphi+\delta,
\end{equation}
where $\delta$ denotes the phase-calibration error.

The postselected state, up to an overall normalization
factor, becomes

\begin{equation}
\ket{\psi_\perp}
+
\alpha(1-e^{i\delta})\ket{\phi}.
\end{equation}

The magnitude of the residual reference-state component is

\begin{equation}
|\alpha||1-e^{i\delta}|
=
2|\alpha|\left|\sin\frac{\delta}{2}\right|
\approx |\alpha||\delta|,
\end{equation}
where the approximation holds for small $|\delta|$.

The ideal normalized projected state is
\begin{equation}
\ket{\widetilde{\psi}_\perp}
=
\frac{\ket{\psi_\perp}}{\sqrt{1-|\alpha|^2}}.
\end{equation}

In the presence of a phase error $\delta$, the normalized
postselected state becomes
\begin{equation}
\ket{\chi_\delta}
=
\frac{
\ket{\psi_\perp}
+\alpha(1-e^{i\delta})\ket{\phi}
}{
\sqrt{
1-|\alpha|^2+4|\alpha|^2\sin^2(\delta/2)
}
}.
\end{equation}

Using $\braket{\phi}{\psi_\perp}=0$, the fidelity between
the ideal and actual projected states is
\begin{align}
F(\delta)
&=
|\braket{\widetilde{\psi}_\perp}{\chi_\delta}|^2
\nonumber\\
&=
\boxed{
\frac{1-|\alpha|^2}{
1-|\alpha|^2+4|\alpha|^2\sin^2(\delta/2)
}
}.
\end{align}

Thus, the residual amplitude is first order in the
phase error, while its squared magnitude is second order.
The fidelity expression above assumes exact overlap-magnitude estimation
and otherwise ideal circuit operations, consistent with
Eq.~\eqref{eq:ancilla_only_fidelity}.

\subsection{Postselection Success Probability}

The following probabilities refer to a single ideal circuit execution.
For the interference protocol, we also assume exact magnitude and phase
calibration.

For the compute-mark-uncompute protocol, the unnormalized selected
ancilla branch is $\ket{\psi_\perp}\ket{0}_A$. Its squared norm gives
\begin{equation}
\boxed{
P_{\mathrm{succ}}^{\mathrm{CMU}}
=
1-|\alpha|^2.
}
\end{equation}

For the equal-weight interference construction, the unnormalized selected
ancilla branch is
$\cos(\theta/2)\ket{\psi_\perp}\ket{0}_A/\sqrt{2}$.
Using $\tan(\theta/2)=|\alpha|$, its success probability is
\begin{equation}
\boxed{
P_{\mathrm{succ}}^{\mathrm{INT}}
=
\frac{1}{2}\cos^2\!\left(\frac{\theta}{2}\right)(1-|\alpha|^2)
=
\frac{1-|\alpha|^2}{2(1+|\alpha|^2)}.
}
\end{equation}

The factor $\frac{1}{2}\cos^2(\theta/2)$ comes from the equal-weight
ancilla preparation and rotation in the interference circuit; those
operations are absent from the compute-mark-uncompute circuit.

Thus, for $|\alpha|<1$, the compute-mark-uncompute protocol has a higher postselection probability in the constructions considered here. This difference alone does not determine the overall implementation cost, which also depends on circuit resources and calibration overhead.

Upon successful postselection and exact calibration, both protocols
produce the same normalized state,
\begin{equation}
\boxed{
\ket{\widetilde{\psi}_\perp}
=
\frac{\ket{\psi_\perp}}{\sqrt{1-|\alpha|^2}}.
}
\end{equation}

\section{Potential Applications}\label{sec:applications}

The ability to project quantum states onto orthogonal subspaces is an important primitive that appears throughout quantum computing. The two constructions analyzed here are not tied to a particular application and may be incorporated into quantum algorithms requiring coherent removal of known state components.

One immediate application is excited-state computation in quantum chemistry. Variational excited-state algorithms commonly require orthogonality constraints or deflation mechanisms to prevent convergence toward previously computed lower-energy eigenstates \cite{higgott2019,nakanishi2019}. The projection constructions analyzed here provide a direct mechanism for removing known eigenstates from the optimization landscape without explicitly modifying the underlying Hamiltonian.

These constructions may also prove useful in quantum error correction. Projection onto computational subspaces or removal of leakage states constitutes an important operation when a logical computational space is embedded within a larger physical Hilbert space \cite{wood2018}. Whenever the leakage subspace can be represented by known quantum states, the constructions provide an approach for eliminating these components before subsequent computation.

Another natural application arises in variational quantum algorithms. During optimization, orthogonality constraints frequently appear in multi-state optimization and excited-state variational eigensolvers \cite{higgott2019,nakanishi2019}. The projection framework examined here provides an alternative mechanism for enforcing such constraints directly at the quantum-state level rather than incorporating them solely into the classical optimization objective.

Projection operations are similarly encountered in quantum simulation, quantum control, and Hamiltonian engineering. Known invariant subspaces, unwanted symmetry sectors, or previously explored portions of Hilbert space may be removed through repeated application of these constructions, thereby restricting subsequent evolution to the desired subspace.

More broadly, the constructions analyzed here implement a projective filtering operation that may be useful within larger quantum algorithms.

\section{Discussion}\label{sec:discussion}

The two protocols demonstrate that the same non-unitary projection can be realized through substantially different distributions of quantum and classical resources. The compute-mark-uncompute construction concentrates the required resources into coherent reversible computation and a multi-controlled marking operation. The interference construction avoids multi-controlled state marking by shifting part of the burden to controlled branch preparation, overlap estimation, phase calibration, and repeated postselected experiments. In its ancilla-only calibration variant, phase updates require neither $U^\dagger$ nor data-register measurement, though the initial estimate of $|\alpha|$ still uses both.

This distinction is particularly relevant because the relative costs of logical ancillas, multi-controlled non-Clifford operations, measurements, and classical feed-forward depend strongly on the underlying quantum architecture. The protocols should therefore not be interpreted as universally ordered alternatives. Rather, they provide different implementations of the same logical primitive, with the preferred implementation determined by the resource regime and the information already available about the input state.

The present work also illustrates a broader design philosophy for quantum algorithms. Instead of searching for a unique implementation of a given mathematical operation, multiple quantum realizations may coexist, each optimized for different resource constraints. Such alternative implementations become increasingly important as quantum hardware continues to evolve, with different architectures exhibiting distinct limitations in qubit count, gate fidelity, connectivity, coherence time, and measurement speed. Future quantum software frameworks may therefore benefit from selecting among several algorithmic realizations of the same logical operation according to the characteristics of the underlying hardware.

Several directions remain open for future investigation. A rigorous finite-noise convergence analysis of the proposed ancilla-only phase calibration would further strengthen the theoretical foundations of the interference protocol. Likewise, optimized overlap-estimation procedures, readout-error-aware comparisons of the two calibration signals, and fault-tolerant implementations of both projection methods remain important topics for future research. Experimental demonstrations on contemporary quantum hardware, at least for the interference-based protocol with ancilla-only phase calibration, would also provide valuable insight into the utility of the protocols.

\section{Conclusion}\label{sec:conclusion}

We have analyzed an ancilla-assisted interference construction for
projecting a quantum state onto the orthogonal complement of a
known reference state, using a compute-mark-uncompute realization
of the established complementary projective measurement as a
comparison baseline. The latter removes the reference component
without overlap estimation, while the interference construction
uses destructive interference and avoids multi-controlled marking
at the expense of overlap estimation and phase calibration.

For the interference construction, we examined two
phase-calibration methods, including an ancilla-only approach
that avoids repeated inverse state preparation and data-register
measurements during the phase-calibration loop. The interference
analysis assumes reproducible coherent preparations of the input
and reference branches. Under exact calibration, both constructions
produce the same normalized projected state when the orthogonal
component is nonzero. We established their mathematical correctness
under the stated assumptions and compared their resource
requirements, statistical limitations, and implementation
trade-offs.

The compute-mark-uncompute realization requires inverse reference-state preparation and a multi-controlled marking operation. The interference construction instead requires controlled state preparation, an initial overlap-magnitude estimate, and phase calibration. Residual-overlap calibration uses inverse reference-state preparation and data-register measurements during the calibration loop; ancilla-only calibration omits these operations from that loop. The relative practicality of the constructions depends on the available hardware resources and the costs of their required operations.

\section*{Acknowledgements}
\noindent
The author thanks QpiAI India Pvt. Ltd. for providing resources and support for this work.

\section*{Author Contributions}
\noindent
The author conceived the study and the phase-calibrated interference
construction, performed the theoretical derivations and comparative
analysis with compute-mark-uncompute protocol, and prepared the manuscript.

\section*{Competing Interests}
\noindent
The author is a named inventor on a filed U.S. patent application that makes use of the phase-calibrated interference method discussed in this manuscript.

\section*{AI Disclosure}
\noindent
OpenAI's ChatGPT (Codex, including GPT-6 Sol) assisted with language
editing, manuscript proof reading, manuscript organization, organizing derivations, and identification of relevant literature. The author reviewed and independently verified the suggestions incorporated into the manuscript and takes full responsibility for its scientific content, references, and conclusions.

\bibliographystyle{unsrt}
\bibliography{references}

\end{document}